# Visual-Intuition Machine Learning Pedagogy and Digital Architectural Agency: A Multi-Cohort Study with Longitudinal Institutional Records

Robert Alphinas and Torben Tambo[*]

Department of Business Development and Technology, Aarhus University,
Birk Centerpark 15, 7400 Herning, Denmark

* Corresponding author: torbento@btech.au.dk

## Abstract

Non-computer-science engineering students often enter machine learning education with strong professional knowledge but limited programming and mathematics experience. This study examines a course in which instruction shifted progressively toward an architecture-first, visual-intuition approach, and asks what can and cannot be said about that period based on the available evidence. A multi-cohort mixed-methods case study drew on institutional records and graduate data from a Danish postgraduate engineering programme: grades from 130 students across eight spring examination terms (2019–2026), evaluations from 47 respondents across five cohorts, and a retrospective survey of 40 graduates including 29 qualitative responses. Non-parametric tests, Spearman correlations, and inductive thematic analysis were used. Academic outcomes remained high across successive course designs, with no statistically significant differences between examination cohorts. Graduates most frequently recalled the mechanisms through which machine learning algorithms operate rather than specific programming syntax, and many reported greater confidence in discussing and evaluating machine learning applications. These findings provide a rationale for further testing of an instructional sequence in which visual explanations, situated engineering problems and conceptual reasoning precede formal notation and coding. Digital architectural agency is proposed as a provisional framework for understanding how such learning may support professionals who must evaluate and govern AI-enabled systems, with support strongest at the individual level and absent at the collective level. Examination format, cohort composition and the availability of machine learning tooling also changed across the period, so the findings are context-specific associations rather than effects of the instructional approach.

***Keywords:*** *machine learning education; digital architectural agency; visual-intuition pedagogy; longitudinal study; non-traditional engineering students; engineering education*

## 1. Introduction

Non-traditional students, defined here as postgraduate engineering students whose undergraduate training is in industrial, electrical, or management engineering rather than computer science, and who therefore enter ML education without prior programming fluency or advanced mathematics coursework, face a persistent structural problem in machine learning (ML) education. The study is situated in an engineering programme, but the pedagogical challenge it addresses is not unique to engineering: any postgraduate professional programme that must develop ML competence without prior coding fluency faces the same structural tension (Abichandani et al., 2023; Fudge et al., 2025). Dominant pedagogical models, rooted in computer science, statistics, and applied mathematics, privilege formal mathematical reasoning and programming-centric implementation (Beldad

& Miedema, 2026). These approaches assess success through coding proficiency and the reproduction of established computational procedures, criteria well-suited to mathematically specialised CS cohorts but often exclusionary for engineers who possess substantial domain expertise in organisational systems and physical processes yet lack prior exposure to formal software development or advanced calculus (Beldad & Miedema, 2026). Without a conceptual foundation for reasoning about ML, engineers risk misusing available tools in ways that may be suboptimal for the systems they govern (Fudge et al., 2025).

This problem is increasingly consequential for engineering education (Weerts & Pechenizkiy, 2022). As ML systems become embedded in industrial processes, supply chains, and organisational strategy, engineering graduates must engage with them not merely as technical tools but as mechanisms for designing, governing, and communicating about complex socio-technical systems (Gibson et al., 2023). Industrial practice increasingly demands professionals capable of architectural reasoning: framing organisational problems in data-driven terms, evaluating model outputs under uncertainty, and translating technical findings across disciplinary boundaries (Schleiss et al., 2022). A persistent focus on algorithmic syntax (Bearman & Ajjawi, 2023) can obscure the underlying mechanisms of reasoning rather than treating them as a learning outcome. Recent evidence indicates that even when students achieve gains in data handling, their understanding of model mechanisms often remains unchanged, a cross-contextual transfer challenge that conventional methods may fail to resolve (Yılmaz & Gök, 2025).

The argument of this paper can be stated in four steps. First, non-CS engineering students face particular barriers in ML education designed for CS cohorts. Second, these students need architectural reasoning, the capacity to frame, evaluate, and communicate about ML systems, not only coding fluency. Third, longitudinal evidence on whether any pedagogical approach supports retention and professional transfer for this population remains scarce; most studies measure immediate outcomes such as pass rates, satisfaction, or short-term skill gains (Marques et al., 2020). Fourth, the present study addresses this gap through three complementary evidence streams spanning eight years (2019–2026), examining how an architecture-first, visual-intuition approach was associated with academic outcomes, reported confidence, and professional transfer.

This study proposes that ML education for non-traditional engineers may be usefully framed around the development of digital architectural agency (DAA), understood as a layered professional capability spanning personal control over technical tools, the capacity to work alongside AI systems in organisational settings, and a critical stance toward AI-enabled infrastructures. The practical aim behind the term is a modest one. It is to help students build a workable mental model of how ML systems behave, so that they can continue to navigate their own learning using the technologies available to them rather than depending on specialist intermediaries. Framed in this way, DAA functions as an interpretive lens for reading the empirical findings rather than as a claim about what ML education in general must become. The construct builds on recent work reframing ML instruction for non-specialists (Cotrini et al., 2026). Forming this agency is approached through an architecture-first sequence (Hackl et al., 2026): introducing algorithmic mechanisms through visual representations and plain-language reasoning before formal notation, then scaffolding toward implementation as conceptual confidence develops. The argument draws on data from the ML Fundamentals and Applications course at the host institution, across three pedagogical designs and three evidence streams.

The paper proceeds as follows. Section 2 reviews the literature across four threads and derives the digital architectural agency framework. Section 3 presents the multi-cohort, aggregate-level mixed-methods case-study design and the three evidence streams on which it draws. Section 4 reports integrated results as four principal findings. Section 5 discusses implications and alternative explanations. Section 6 states the contributions, limitations, and conclusion.

## 2. Literature Review and Theoretical Framework

This section reviews the engineering education literature across four related strands of literature, engineering ML competence, mathematical gatekeeping, situated learning, and digital agency, and synthesises these into the digital architectural agency framework that guides this study.

### 2.1 Engineering ML Competence: From Algorithmic Execution to Architectural Reasoning

Machine learning education has historically tended to produce what this paper calls “code users” rather than “digital architects.” Within the dominant coding-first tradition, success is evaluated through prediction accuracy, coding correctness, and the reproduction of established pipelines. These measures were well adapted to homogeneous CS cohorts but are poorly suited to the heterogeneous, professionally oriented populations that increasingly populate postgraduate engineering ML programmes (Sulmont et al., 2019). Foundational ML knowledge has been reframed, not as an advanced mathematical specialism but as a core competence for modern engineers (Fudge et al., 2025), one that should be accessible without prior coding fluency.

Recent curricular reforms advocate moving from methods-first to application-driven instruction: beginning with authentic problem formulation before introducing algorithmic syntax may deepen professional engagement and help students appreciate the organisational impact of analytics (Webb et al., 2021). Multidisciplinary models, integrating engineering, mathematical, algorithmic, and ethical components in a modular structure, may serve non-traditional cohorts better than unified mathematical sequences (Beldad & Miedema, 2026). Despite these reforms, a diagnostic gap persists: data-driven interventions suggest that while students achieve gains in data handling, their conceptions of the inner workings of models often remain unchanged (Yılmaz & Gök, 2025). Students may acquire procedural competence without architectural understanding, the ability to run a model without explaining its mechanism, evaluating its outputs, or adapting it to a novel organisational problem. This gap between procedural execution and architectural comprehension is the central challenge the present study examines (Camuffo et al., 2026; Cheung & Dall’Asta, 2024).

### 2.2 Mathematical Gatekeeping and the Non-CS Barrier

A structural challenge specific to non-traditional engineering ML cohorts is what the literature identifies as mathematical gatekeeping (Tawfik et al., 2025): the implicit treatment of prior computational fluency as a prerequisite for participation rather than a capability developed through guided practice. Comparative studies between computer science (CS) and non-CS students, including industrial design, electrical, and management engineering, suggest that foundational mathematical differences are associated with both learning outcomes and technical self-efficacy (Sulmont et al., 2019). Students without CS backgrounds frequently perceive ML as a black box, which may reduce experimentation and generate the belief that artificial intelligence (AI) development belongs to a mathematically elite cohort (Arboleda et al., 2023; Bearman & Ajjawi, 2023).

This perception has potential consequences for professional reasoning. Evidence suggests that when engineering students attempt to explain model outcomes, those with technical dominance may lack the qualitative explanatory evidence required for robust engineering practice, while those relying on visual explanations may lack rigour (Bearman & Ajjawi, 2023; Naseri et al., 2026; Sommeillier et al., 2021). Bridging this gap is associated with scaffolding techniques that move progressively from visual programming and graphical interfaces toward formal coding, allowing students to develop conceptual intuition before confronting syntax barriers (Arboleda et al., 2023; Sundberg & Holmström, 2024). The visual-intuition approach examined in this study operationalises this scaffolding trajectory: colour-coded matrix diagrams and plain-language metaphors precede formal notation, so that the formula may arrive as recognition rather than as an entry barrier.

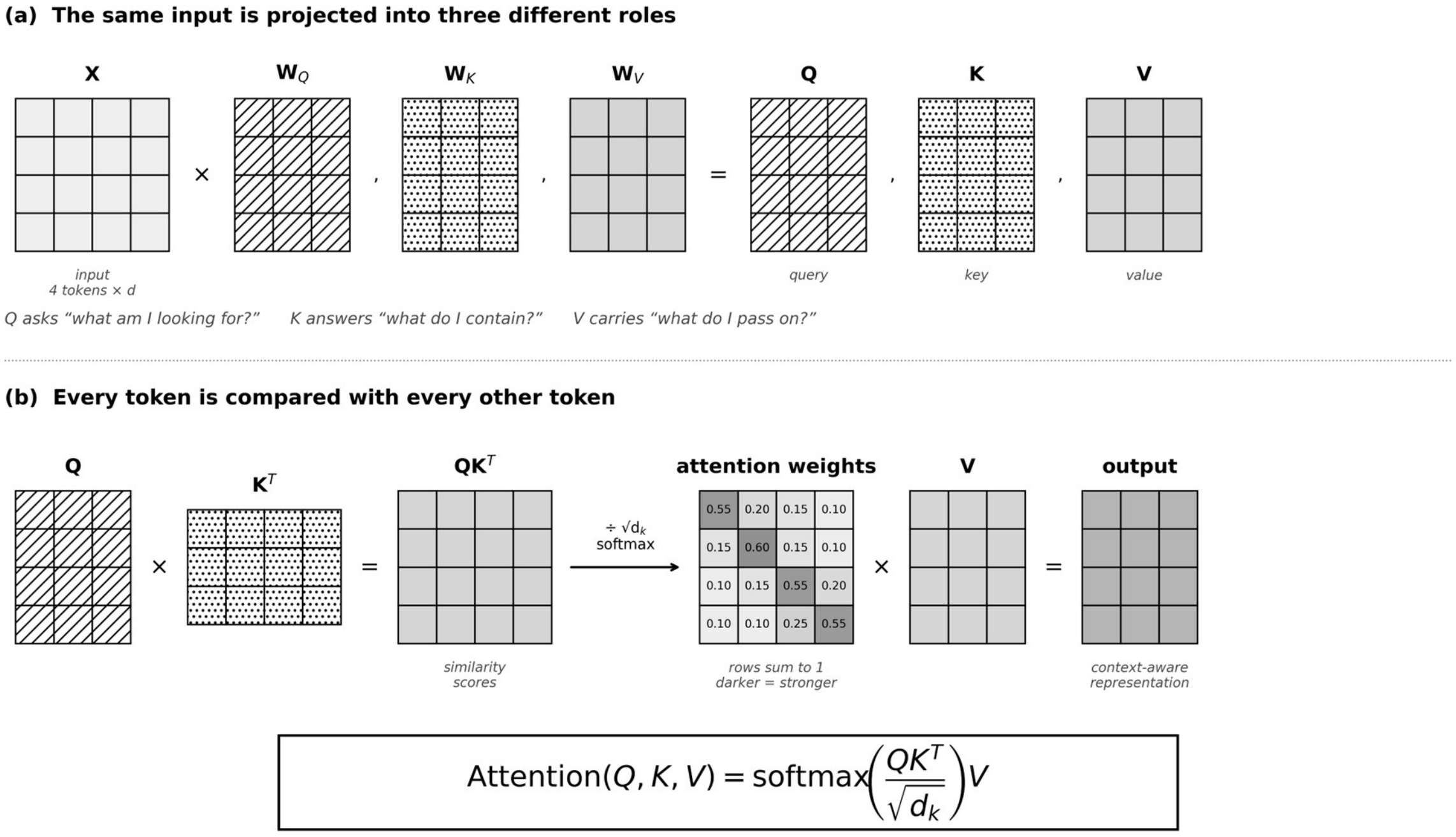

Figure 2.1. Scaled dot-product attention presented as a matrix diagram.

Figure 2.1 illustrates how this sequencing works in practice for the attention mechanism that underpins transformer encoders. Panel (a) shows that the input matrix X is multiplied by three separate weight matrices, producing a query, a key and a value representation of the same tokens. Students are asked what each of the three is for before any notation is introduced: the query expresses what a token is looking for, the key expresses what it contains, and the value carries what it passes on. Panel (b) shows the comparison step. Multiplying Q by the transpose of K produces a square matrix comparing every token with every other token; dividing by the square root of the key dimension keeps these scores in a workable range, and applying softmax across each row turns them into weights that sum to one. Multiplying those weights by V produces an output in which each token has absorbed information from the tokens it attended to most strongly. Only once students can narrate this sequence in their own words is the closed-form expression shown, at which point the formula reads as a summary of a mechanism they have already followed rather than as a barrier to entry.

The consequences of mathematical gatekeeping may extend beyond the immediate learning encounter. When students develop the conviction that ML is fundamentally inaccessible to those without CS backgrounds, they may bring a defensive posture to subsequent professional encounters with AI systems (Nieto-Leal et al., 2026; Sibia et al., 2025; Sulmont et al., 2019): deferring to computational specialists, accepting model outputs without interrogation, and declining opportunities to shape AI-enabled projects from the early problem-framing stage. This deferral is a recognised failure mode of conventional ML education for non-CS engineers. The visual-intuition approach is designed to address this passivity at the entry point: by making the mechanism comprehensible before the notation is introduced, it aims to remove the symbolic barrier that may sustain the exclusionary perception. Whether this produces a durable shift in professional orientation is one of the questions this study examines through its longitudinal graduate survey.

## 2.3 Situated Learning, Self-Efficacy, and Longitudinal Development

Non-traditional engineering cohorts, including adult learners, first-generation students, and those from industrial or management backgrounds, typically enter ML programmes with substantial domain expertise but variable digital literacy (Anders & Dux Speltz, 2025; Laupichler et al., 2022). Situated learning, replacing abstract benchmarks with cases that resonate with students’ specific engineering discipline, has been associated with stronger engagement and better performance than generic contexts (Boutilier & Chan, 2023). When students perceive ML as a tool for solving problems within their own professional world, they may shift from subjective anxiety to intersubjective engagement, allowing existing domain knowledge to function as scaffolding for technical comprehension (Santos-Jaén et al., 2025).

Self-efficacy, the student’s belief in their capacity to successfully execute a technical task, is a noted predictor of persistence in software-intensive domains and career-oriented readiness. Longitudinal studies suggest that competency development is uneven across demographic and institutional factors and may require targeted instructional support across the full academic journey (Low & Kalender, 2024). A two-year study found that while engineering students developed motivation and digital literacy, their methodological capacity to apply AI tools in complex vocational settings remained limited without sustained scaffolding. In vocational contexts, theoretical and practical competencies appear to be intertwined rather than sequentially ordered (Barr et al., 2025; Yan, 2025). As AI-assisted coding reduces implementation barriers, the distinguishing professional competence may shift from syntax production toward critical evaluation and governance of computational outputs (Feng et al., 2025; Peñaranda, 2026; Zhai et al., 2026), providing both a theoretical rationale and a practical motivation for an architecture-first pedagogy.

The maturation of generative AI sharpens this argument. When a working implementation can be produced from a natural-language prompt, the scarce and durable competence is no longer the production of syntax but the capacity to judge whether the generated artefact is appropriate, to anticipate its failure modes, and to situate it within an organisational decision (Wilson & Burleigh, 2026). This is a competence of evaluation and orchestration rather than recall, and it maps directly onto the architectural-reasoning construct examined here. Critically, generative tools can lower the access barrier for non-CS engineers, removing the syntax obstacle that mathematical gatekeeping erects, but only if students already possess the conceptual grounding required to interrogate model output rather than accept it uncritically. Without that grounding, AI assistance may deepen rather than dissolve the black-box problem, replacing one form of deference (to a specialist colleague) with another (to an opaque tool). An architecture-first pedagogy that establishes mechanism comprehension before implementation is therefore not merely compatible with the generative-AI era; it is arguably a precondition for using such tools responsibly in engineering practice.

## 2.4 Digital Architectural Agency: The Theoretical Framework

This study develops, provisionally and through a single case, a way of describing ML education for non-traditional engineers as the formation of digital architectural agency (DAA), a move from treating course outcomes as skill acquisition toward treating them as the development of a layered professional identity. Used in this way, the framing shifts what is treated as educational success, from coding fluency toward architectural reasoning, and what is treated as the residue of learning, from recallable syntax toward durable comprehension of mechanism. The conceptual hierarchy of this study is as follows: the ‘intervention’ is the architecture-first, visual-intuition instructional approach; the ‘mechanisms’ are lowered symbolic barriers, situated comprehension, and instructor modelling; the ‘competence outcome’ is architectural reasoning; and DAA is the longer-term theoretical interpretation of that competence, the professional identity horizon toward which the evidence points. To make the concept review-friendly and empirically tractable, this study defines it operationally as a layered phenomenon across three nested levels, each linked to observable indicators in the data (Table 2.1). Subjective agency refers to the individual’s personal confidence and control over technical tools. Intersubjective agency refers to the capacity to work alongside, explain, and evaluate AI systems within professional ecosystems. Collective digital agency, following Murray-Rust et al. (2024), denotes a distributed critical relationship between human actors and digital artefacts, in which learners take a constitutive rather than passive stance toward the technologies they use. This study evidences subjective agency and, less directly, parts of intersubjective agency. The three levels are not equally supported by the present evidence, and it is worth stating the asymmetry plainly. The subjective level is the best evidenced: confidence and perceived control are measured directly by survey items and appear independently in the qualitative themes. The intersubjective level is addressed only indirectly, through graduates’ accounts of explaining and evaluating ML with colleagues, with no observation of those exchanges themselves. The collective level is not supported by evidence in this study at all; it is a theoretical extension, included because it names the horizon toward which the other two levels point, and it should be read as a proposal for future investigation rather than as a finding. DAA is therefore offered as a provisional interpretive framework developed through this case rather than as a validated model, and the uneven support across its three levels is itself the clearest agenda for further work.

**Table 2.1. Operational definition of digital architectural agency and its empirical indicators**

| Agency level | Definition (this study) | How it is observed / measured |
| --- | --- | --- |
| **Subjective agency** | Personal confidence and control over ML tools and concepts | Career Impact confidence item (Q18a, $M = 4.45$) and Technology Confidence item (Q19); Theme T3 (Confidence & Technology Openness, 38%) |
| **Intersubjective agency** | Capacity to explain, evaluate, and reason about ML mechanisms with others | Theme T5 (Conceptual/Algorithmic Foundation, 55%); Instructor Role – Career Impact association ($\rho = 0.406$ after correction, Table 4.5) |
| **Collective digital agency** | Critical, constitutive stance toward shaping and governing AI artefacts (proposed level, not operationalised here) | Not measured in this study; see Section 2.4 |

Adopting a Cognitive–Social–Technical perspective (Gibson et al., 2023), engineering education can reposition students as designers and knowledge creators rather than passive consumers. Within this framework, the instructor is one element of the teaching design rather than its centre: alongside the sequencing of content and the choice of situated cases, the instructor models architectural reasoning by demonstrating how to frame problems, evaluate uncertainty, and communicate across boundaries. In Cognitive–Social–Technical terms, the instructor may act as one social anchor of the technical adoption process for students who arrive with high domain expertise but uncertain computational confidence. Section 4.3 examines whether this role is associated with later career outcomes and addresses the measurement difficulties involved.

The pedagogical gap that this framework addresses operates at three levels. *Access*: mathematical-first instruction can create barriers to entry for students without prior computational fluency (Ye et al., 2023). *Comprehension*: procedural task completion without architectural understanding, where students run models they cannot explain or adapt. *Professional transfer*: technical competence developed in isolation from the organisational and career contexts in which it must be applied. The multi-cohort design addresses all three levels, tracking immediate academic outcomes, concurrent instructional quality, and retrospective professional trajectories.

### 2.5 Research Aim

The preceding threads converge on the following research question, which spans multiple cohorts, is multi-level in outcome measurement, and oriented towards evidence-based engineering education practice:

**Research Question**

*How is an architecture-first, visual-intuition approach to ML instruction associated with academic outcomes, reported self-efficacy, and professional transfer among non-traditional engineering students over time?*

The question requires an answer that goes beyond single-semester evaluation to capture the *residue of learning*, the architectural competencies and professional confidence that persist after course completion. It calls for the three-stream design detailed in Section 3: institutional grade data for academic outcomes; concurrent evaluation reports for instructional quality conditions; and retrospective graduate survey data for what graduates carry into professional life.

## 3. Methodology

### 3.1 Research Design and Course Context

This study employs a multi-cohort, pragmatic mixed-methods design drawing on longitudinal institutional records spanning 2019–2026 to examine how successive pedagogical designs were associated with the development of digital architectural agency in a non-CS postgraduate engineering cohort. Institutional records spanning eight years were used to track assessed outcomes across successive course designs, while the graduate survey was used to capture the residue of learning, the competencies and professional confidence that persist after course completion, a dimension single-semester evaluations cannot access (Park et al., 2018).

Course context. The setting is the ML Fundamentals and Applications course within a postgraduate (M.Sc.-level) engineering programme at a Danish business-and-technology faculty. In internationally recognisable terms, the programme is closest to an M.Sc. in Engineering (Business and Technology) or, in mainstream terms, industrial engineering. The course carries a standard semester workload and is assessed by an individual oral examination based on a project, graded on the Danish national seven-point scale (12, 10, 7, 4, 02, 00, −3). Students are predominantly industrial, electrical, and management engineers, a non-CS cohort characterised by high organisational and domain expertise and variable prior computational confidence (Polasik et al., 2021).

Pedagogical designs (“eras”). The eight-year period is organised into three pedagogical designs. To avoid ambiguity, these are defined as *dominant teaching designs* with non-overlapping primary periods, not as overlapping calendar windows: Era 1, mathematical-first instruction (2019–2020); Era 2, transitional situated visual scaffolding (2021–2023); and Era 3, mature visual-intuition approach (2024–2026). Era 1 centred on formal derivations and slide-based algorithm instruction; Era 2 introduced discipline-specific situated cases with emerging visual representations (Boutilier & Chan, 2023); and Era 3 consolidated these into an approach built on colour-coded matrix demonstrations, plain-language metaphors, and formula-last sequencing (Arboleda et al., 2023; Sundberg & Holmström, 2024). All tables and figures in this paper use this same era logic. It should be stated at the outset what this design can and cannot support. The eras are periods in the life of one course, not experimental conditions. Across the same eight years the examination format was refined, the composition and size of the cohorts varied, and the wider availability of machine learning tooling changed substantially, with generative AI becoming widely accessible during the final two eras. The evidence streams cannot be linked at the individual level. No design of this kind can isolate the contribution of the instructional approach from these co-occurring changes. The claims made in this paper are correspondingly bounded: that the redesign was not accompanied by an observable reduction in assessed academic outcomes, and that graduates of the course subsequently report conceptual understanding and professional confidence. Neither claim requires, or is offered as, evidence that one instructional form produced those outcomes.

## 3.2 The Three Evidence Streams

The study draws on three complementary evidence streams, each addressing a distinct temporal window. They are described as complementary rather than independent: all three originate in the same course at the same institution, the same individual may appear in more than one stream, and two of the three are self-reported. What the combination offers is breadth of vantage point rather than methodological independence, and consistency across streams is therefore treated as mutual consistency rather than as confirmation from unrelated sources. The grade register and the graduate survey concern the spring examination cohorts, whereas the course evaluations are collected each year at the close of the teaching period; the two are therefore reported as complementary but separate streams, and the evaluation data are used only to characterise concurrent instructional quality rather than to explain spring grades directly. Table 3.1 summarises their scope, period, sample, source, and analytic purpose. Because the streams are separately collected and partially anonymised, individual-level linkage across all three is not possible, and the study is therefore best characterised as a multi-cohort, aggregate mixed-methods case study drawing on longitudinal institutional records rather than individual-level longitudinal tracking; the graduate survey spans cohorts from 2019 to 2026 (the most recent graduation year), covering the full period of the pedagogical transformation.

**Table 3.1. Overview of the three evidence streams. Grade statistics cover the 130 candidates who sat and were graded at the spring examination across eight terms (2019–2026).**

| Dataset | Period | N | Data source | Analytic purpose |
| --- | --- | --- | --- | --- |
| **Grade register** | 2019–2026<br>(8 spring exam terms) | 130 candidates (spring exam candidates only) | Institutional records, Danish 7-point scale | Immediate academic outcomes: mean grade, grade distribution, top-grade attainment, between-term comparison |

| Dataset | Period | N | Data source | Analytic purpose |
| --- | --- | --- | --- | --- |
| **Course evaluation reports** | 2022–2026<br>(5 cohorts) | 47 respondents | Standardised institutional course evaluations, 5-point Likert (N = 47; five cohorts 2022–2026; response rates 50–67%) | Concurrent instructional quality: outcome, organisation, instructor communication, inspiration (N = 47 across five cohorts) |
| **Graduate survey** | Deployed 2026; cohorts 2019–2026 (graduated) | 40 respondents (29 with qualitative answers); response rate of approximately 33% | Researcher-designed retrospective survey; 26 five-point Likert items, one ranking item, 4 open prompts | Long-term career impact, self-efficacy, qualitative residue of learning |

Inclusion and exclusion. Grade-based statistics are restricted to the 130 candidates who sat the spring examination and received a grade on the seven-point scale. Evaluation and survey analyses include all respondents who completed the relevant instrument. The same individual may appear in more than one dataset (for example, a graded student who later completed the graduate survey), but anonymisation prevents cross-stream identification; consistency across streams is therefore evaluated at the aggregate level, not the individual level.

### 3.3 Survey Instrument and Scale Construction

The graduate survey instrument was assembled by adapting items from established course-experience and self-efficacy instruments to the ML context. Teaching Design and Teaching Quality items were adapted from standard course-experience questionnaires; Career Impact and Technology Confidence items were adapted from self-efficacy scales for technology use; Instructor Role, Assessment Quality and Thesis Experience items were written for this study. Wording was reviewed by the supervising author for construct fit and clarity before deployment. As an internal instrument administered to the institution’s own graduates, no external licensing permissions were required. The instrument was not formally piloted, which is acknowledged as a limitation: the Career Impact scale’s marginal reliability and the wording overlap identified in Section 4.3 are both the kind of problem a pilot would have surfaced. Six composite scales were developed and tested for internal consistency using Cronbach’s alpha, yielding values from 0.688 (Career Impact) to 0.802 (Assessment Quality). Five of the six scales met or exceeded the conventional 0.70 threshold; the Career Impact scale ($\alpha = 0.688$) fell marginally below it, which is acceptable for a short three-item scale in exploratory research but is noted here as a limitation and treated with appropriate caution. The Instructor Role scale ($\alpha = 0.788$) measured the perceived influence of instructor enthusiasm and knowledge on career orientation; the Career Impact scale ($\alpha = 0.688$) assessed self-efficacy and professional-identity formation. Open-ended prompts invited graduates to reflect on their confidence in overseeing AI/ML projects, the tools most useful for interdisciplinary communication, and their perception of the shift from manual coding toward conceptual orchestration enabled by generative AI (Alphinas & Tambo, 2024).

Table 3.2 presents the complete survey instrument. The evaluation data informing Section 4 are based on $N = 47$ respondents across five cohorts (2022–2026). All quantitative items use a 5-point Likert scale (1 = Strongly disagree / Poor; 5 = Strongly agree / Excellent). Item codes (Q3 – Q18) correspond to the composite scale identifiers used throughout the manuscript. The four open-ended qualitative prompts (Q20 – Q23) yielded the 29 valid responses analysed in Section 3.4.

**Table 3.2. Graduate survey instrument (N = 40); all Likert items scored 1 = Strongly disagree/Poor to 5 = Strongly agree/Excellent.**

| Scale | Item | Survey question / statement | Response scale |
| --- | --- | --- | --- |
| Background | **B1** | In which graduation year did you complete the ML Fundamentals and Applications course? | Drop-down (2019–2026) |
| | **B2** | How would you describe your professional role at the time of this survey? | Free text |
| | **B3** | To what extent does your current job involve the use of machine learning or AI systems? | 5-pt Likert |
| | **B4** | Did you write your master’s thesis on an ML-related topic? | Yes / No |
| | **B5** | Before taking this course, how would you describe your prior experience with machine learning? | 5-pt Likert |
| *Scale 1, Teaching Design ($\alpha = 0.726$; composite $M = 4.47$)* | | | |
| Teaching Design (Q3) | **Q3a** | The course improved my understanding of core machine learning concepts. | 5-pt Likert |
| | **Q3b** | The content was well-structured and logically sequenced. | 5-pt Likert |
| | **Q3c** | The balance between theory and practical application was appropriate. | 5-pt Likert |
| | **Q3d** | The course materials (slides, diagrams, examples) were clear and helpful. | 5-pt Likert |
| *Scale 2, Teaching Quality ($\alpha = 0.750$; composite $M = 4.52$)* | | | |
| Teaching Quality (Q4) | **Q4a** | The instructor communicated complex concepts clearly. | 5-pt Likert |
| | **Q4b** | The instructor demonstrated deep knowledge of machine learning. | 5-pt Likert |
| | **Q4c** | The teaching pace was appropriate for my level. | 5-pt Likert |
| | **Q4d** | The instructor was responsive to student questions and difficulties. | 5-pt Likert |
| *Component ranking* | | | |
| Course components | **Q7** | Please rank the following course components from most (5) to least (1) valuable for your learning: Lectures, Projects, Self-study, Exercises, Formal examination | Rank 1–5 |
| *Scale 3, Instructor Role ($\alpha = 0.788$; composite $M = 4.62$), highest-rated scale* | | | |
| Instructor Role (Q8) | **Q8a** | The instructor demonstrated strong enthusiasm for the subject. | 5-pt Likert |
| | **Q8b** | The instructor motivated me to explore Machine Learning beyond the course. | 5-pt Likert |
| | **Q8c** | The instructor influenced my interest in pursuing ML-related research or work. | 5-pt Likert |

| Scale | Item | Survey question / statement | Response scale |
|---|---|---|---|
| *Scale 4, Assessment Quality ($\alpha = 0.802$; composite $M = 4.29$)* | | | |
| Assessment Quality (Q9) | **Q9a** | The examination accurately reflected what I had learned in the course. | 5-pt Likert |
| | **Q9b** | The grading process was fair and transparent. | 5-pt Likert |
| | **Q9c** | The examination tasks were relevant to real professional challenges. | 5-pt Likert |
| *Scale 5, Thesis Experience ($\alpha = 0.784$; composite $M = 4.50$), ML-thesis group only* | | | |
| Thesis Experience (Q12) | **Q12a** | The course equipped me with skills I could apply directly in my thesis work. | 5-pt Likert |
| | **Q12b** | The conceptual foundations from the course supported my thesis research. | 5-pt Likert |
| | **Q12c** | I was able to evaluate ML models critically when writing my thesis. | 5-pt Likert |
| | **Q12d** | Overall, the ML course made a positive contribution to my thesis experience. | 5-pt Likert |
| *Scale 6, Career Impact ($\alpha = 0.688$; composite $M = 4.17$)* | | | |
| Career Impact (Q18) | **Q18a** | The Machine Learning course influenced my career path. | 5-pt Likert |
| | **Q18b** | The course increased my confidence in working with advanced technologies. | 5-pt Likert |
| | **Q18c** | Instructor motivation played a role in shaping my professional goals. | 5-pt Likert |
| *Additional quantitative items (used in group comparisons)* | | | |
| Practical relevance | **Q6** | The exercises and projects were practically relevant to real-world engineering problems. | 5-pt Likert |
| ML job usage | **Q15** | In my current role, I regularly use or work alongside machine learning systems. | 5-pt Likert |
| Technology confidence | **Q19** | I feel confident discussing ML systems with technical and non-technical colleagues. | 5-pt Likert |
| *Open-ended qualitative prompts (Q20–Q23)* | | | |
| Conceptual recall | **Q20** | Which concepts or ideas from the ML course do you still recall and use today? Please describe in your own words. | Free text |
| Improvement | **Q21** | If you could change one thing about the course to make it more useful for your professional life, what would it be? | Free text |
| Professional use | **Q22** | Can you describe a specific situation in your professional life where your ML knowledge or thinking has been useful? | Free text |
| Impact statement | **Q23** | In one sentence, how would you describe the long-term impact of this course on your professional identity or career? | Free text |

### 3.4 Analytical Procedures and Qualitative Coding

Quantitative data were subjected to descriptive and inferential analysis. Spearman rank correlation was applied to the graduate survey, given the ordinal nature of Likert items and the sample size ($N = 40$); non-parametric Kruskal–Wallis (KW) tests were applied to the grade register to assess whether differences across terms and eras reached statistical significance. Reported correlations and group comparisons are interpreted as associations within the relevant evidence stream, not as causal effects. Where two scales were found to contain items worded in terms of each other’s construct, the association between them was recomputed in three further models: with the overlapping item removed from the first scale, with it removed from the second, and with both removed simultaneously. Cronbach’s alpha was recalculated for each reduced scale. This procedure is applied to the Instructor Role and Career Impact scales in Section 4.3 and reported in Table 4.5.

For the synthesis in Section 4.5, each claim was classified by the kind of evidence supporting it, distinguishing directly measured outcomes, self-reported experiences, qualitative interpretations, and theoretical inferences. This classification was preferred to a single composite summary because the dimensions involved are not measured on a common footing across the three eras, and a shared scale would imply a precision the data do not support.

### 3.5 Reflexivity, Ethics, and Methodological Limitations

**Researcher-as-participant.** The first author is the course coordinator and one of several lecturers who deliver the course. Teaching is shared across a team, with colleagues contributing sessions, supervising project work, and participating in examination assessment, so the instructional experience reported by students reflects the work of that team rather than a single individual. This dual role as coordinator and researcher offers contextual insight but introduces a risk of confirmation bias in both teaching and interpretation. Three safeguards were applied: institutional grade data and standardised institutional evaluations (neither authored nor scored by the researcher for this purpose) provide anchors external to the retrospective survey; qualitative claims are supported with verbatim quotations; and findings are framed throughout as associations rather than effects.

All survey and evaluation responses were anonymised; grade-register data were de-identified and analysed in aggregate; survey participation was voluntary with informed consent. Four principal limitations require acknowledgement. First, the single-institution focus on a non-CS postgraduate cohort at a Danish business-oriented engineering school means findings require validation in other disciplinary and institutional contexts. Second, the retrospective graduate survey introduces potential recall and self-selection bias, partially mitigated by concurrent grade and evaluation data (Low & Kalender, 2024). Third, the Era 3 grade sample ($n = 49$ across three spring terms: 2024 $n = 10$, 2025 $n = 12$, 2026 $n = 27$) is now comparable in size to Era 1 ($n = 42$) and Era 2 ($n = 39$), though 2026 is the first term with a substantially larger cohort and the pattern should be replicated; Era 3 results are therefore treated as a developing pattern rather than a fully documented effect. Fourth, the single-coder qualitative design, noted above, may limit inter-rater reliability. Accordingly, all findings are presented as associations and consistent patterns rather than causal effects.

## 4. Empirical Analysis and Results: Four Principal Findings

The following four findings draw on the grade register, the evaluation reports, the graduate survey, and the qualitative thematic coding. Each finding is examined against more than one evidence stream, as summarised in Table 4.7 at the close of this section. Because the streams are complementary rather than independent, agreement between them is reported as consistency rather than as corroboration from unrelated sources. For each finding, the result is separated from its interpretation and from an explicit statement of what the finding cannot establish.

Two conventions structure the reporting. First, statistical results are stated with their test, statistic, and p-value, and are described as associations within the relevant evidence stream rather than as effects. Second, where quantitative and qualitative evidence bear on the same claim, both are reported so that convergence (or its absence) is visible to the reader. The four findings are ordered to follow the three levels of the pedagogical gap identified in Section 2.4: access, comprehension, and professional transfer, with Finding 1 addressing whether the access-oriented redesign preserved academic quality, Findings 2 and 3 addressing comprehension and the instructional conditions associated with it and Finding 4 addressing the emerging demand for implementation that points toward professional transfer.

## 4.1 Finding 1: No Observed Reduction in Academic Quality Across the Pedagogical Transformation

**Result:** Across 130 students who sat the spring examination across eight terms (2019–2026), the mean grade was 8.71 and the modal grade was 10 (Very Good) on the Danish seven-point scale. Because the analysis is restricted to students who sat the examination, completion-based measures carry little analytic weight and are not treated as findings here. The informative indicators are grade distribution, mean grade, top-grade attainment, and between-era differences. The grade distribution is negatively skewed (skewness = $-0.89$), with 60.8% of students achieving grades 10 or 12. One student (0.8%) did not pass across the period. A Kruskal–Wallis test of all eight spring examination terms found no statistically significant differences in grade distributions ($H = 5.87$, $df = 7$, $p = 0.554$). This indicates that no decline was statistically detectable at this sample size. It does not establish equivalence between the eras, which would require an equivalence or non-inferiority test with a pre-specified margin; no such margin is claimed here. Table 4.1 presents term-by-term statistics; Fig. 4.1 plots the longitudinal trend.

**Table 4.1. Grade statistics by spring examination term, 2019–2026 ($N = 130$); Kruskal–Wallis test for all eight terms $H = 5.87$, $df = 7$, $p = 0.554$.**

| Term | Era | N | Mean | SD | Median | Pass% | 10–12% | Grade 12% |
|---|---|---|---|---|---|---|---|---|
| 2019 | 1 | 19 | 7.79 | 2.90 | 7 | 100% | 42% | 11% |
| 2020 | 1 | 23 | 8.22 | 3.67 | 10 | 96% | 57% | 26% |
| 2021 | 2 | 16 | 9.44 | 3.16 | 10 | 100% | 69% | 44% |
| 2022 | 2 | 11 | 9.45 | 2.11 | 10 | 100% | 64% | 27% |
| 2023 | 2 | 12 | 9.33 | 2.84 | 10 | 100% | 75% | 25% |
| 2024 | 3 | 10 | 8.20 | 3.68 | 10 | 100% | 60% | 20% |
| 2025 | 3 | 12 | 9.33 | 2.81 | 10 | 100% | 58% | 42% |
| 2026 | 3 | 27 | 8.67 | 2.86 | 10 | 100% | 67% | 15% |
| Overall | All | 130 | 8.71 | 3.05 | 10 | 99.2% | 60.8% | 24.6% |

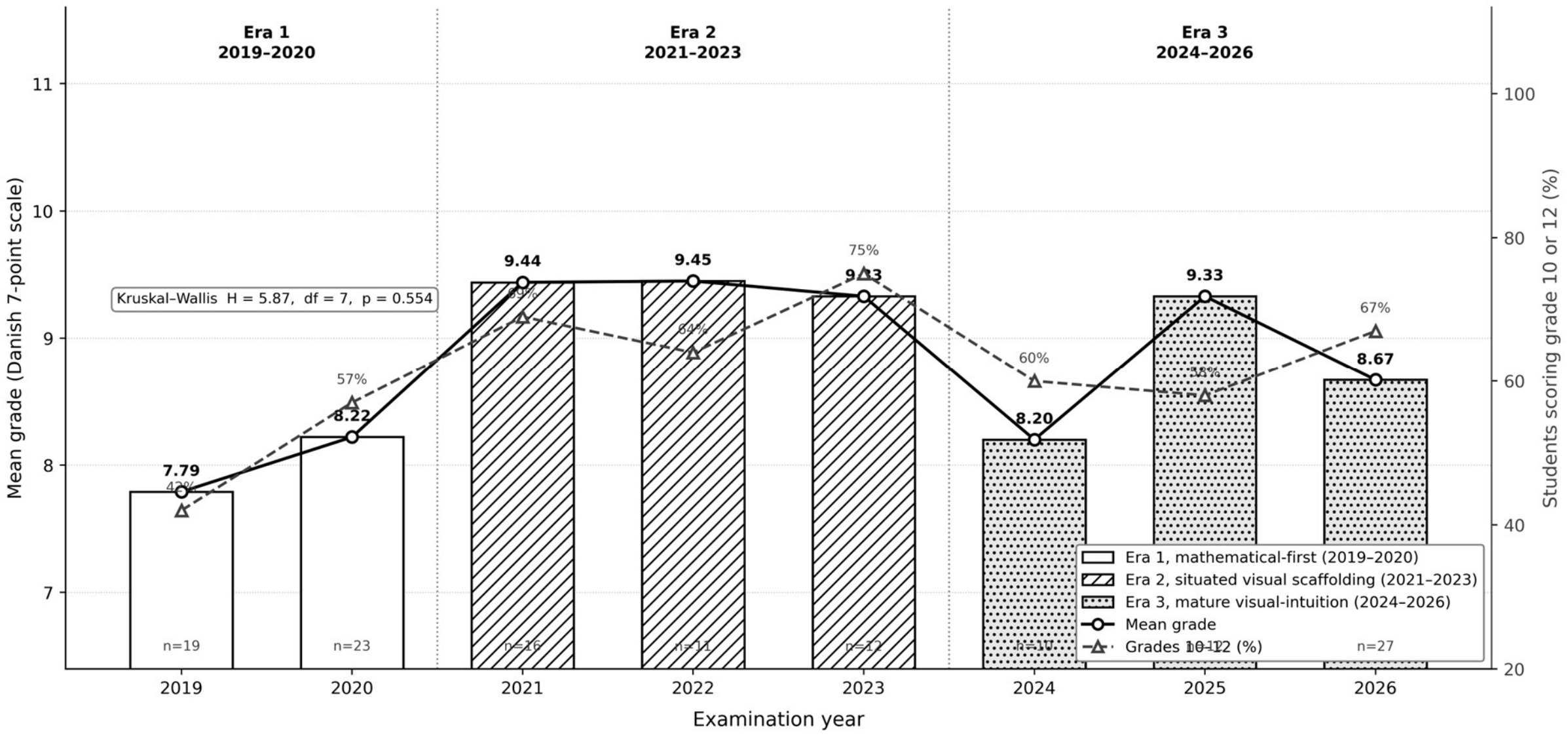

Figure 4.1. Mean grade by spring examination year (2019–2026), $N = 130$.

**Interpretation:** These patterns indicate that the shift from mathematical-first toward visual-intuition instruction was not accompanied by a decline in assessed academic standards in this setting. That is the extent of the claim: the examination format, the cohorts and the surrounding technological context also changed across the period, so the stability of the grade distribution cannot be attributed to the instructional approach alone. Among the students who completed the course, the broad distribution of high grades sits uneasily with the assumption that mathematical gatekeeping is a structural inevitability for non-CS engineering cohorts (Jo et al., 2025; Jin et al., 2024). The Era 1–to–Era 2 difference is the largest in the dataset: the mean grade rose from 8.02 (Era 1, $n = 42$) to 9.41 (Era 2, $n = 39$, three spring terms: 2021, 2022, 2023), a difference of +1.39 points, while top-grade attainment rose from 50% to 69%. The lower standard deviation in 2022 (2.11) relative to the wider spread in the Era 1 terms (up to 3.67 in 2020) is consistent with success being distributed more broadly across the cohort rather than concentrated among a mathematically advantaged subset. This pattern is consistent with a situated-learning interpretation, in which domain-specific cases let students use existing professional expertise as scaffolding (Brown et al., 1989; Tawfik & Kolodner, 2016).

**What this finding cannot establish:** Because the design is observational and single-institution, these grade differences cannot be attributed causally to the pedagogical change; assessment alignment, cohort composition, and local grading practice are plausible co-contributors (as addressed in Section 5.5). Era 3 now encompasses three spring terms (2024, V24-25, $n = 10$, mean = 8.20; 2025, V25-26, $n = 12$, mean = 9.33; and 2026, V26-27, $n = 27$, mean = 8.67), with a combined mean of 8.73 ($n = 49$) and 61% top-grade attainment. The addition of the larger 2026 cohort ($n = 27$) increases the Era 3 sample and is consistent with performance remaining at a comparable level, with no statistically significant differences across terms (KW $p = 0.554$).

## 4.2 Finding 2: Conceptual Understanding and Reported Confidence Under the Visual-Intuition Approach

**Result:** The course evaluation record ($N = 47$ respondents across 2022–2026, five cohorts) and the graduate survey ($N = 40$) jointly provide convergent evidence. Instructor communication held stable across all five evaluation years with a five-year mean of 4.74/5.0, the highest of all eight measured evaluation dimensions and the only metric with no meaningful decline in any cohort. The 2025 cohort awarded a score of 5.0 (all seven respondents selecting the maximum). In 2026, with 18 respondents (58% response rate), instructor communication held at 4.7, consistent with the five-year pattern. Overall outcome in 2026 was 4.3, inspiration 4.5, and course organisation 4.5, indicating stable instructional quality in the mature Era 3 design. Figure 4.2 plots the five-year evaluation trajectory.

The 2024 structural dip, overall outcome 3.8 ($\Delta=-0.7$ from the five-year mean), inspiration 3.8 ($\Delta=-0.9$), organisation 3.7 ($\Delta=-0.8$), is the most instructive negative pattern in the record. Instructor communication held at 4.5 during the same year, creating a 0.7–0.8-point divergence between structural satisfaction and instructional quality. The recovery in 2025 (outcome 4.9, inspiration 4.7, organisation 4.7) and the sustained scores in 2026 (outcome 4.3, inspiration 4.5, organisation 4.5, instructor communication 4.7) suggest that evaluations improved after the initial transition, across two consecutive cohort cycles.

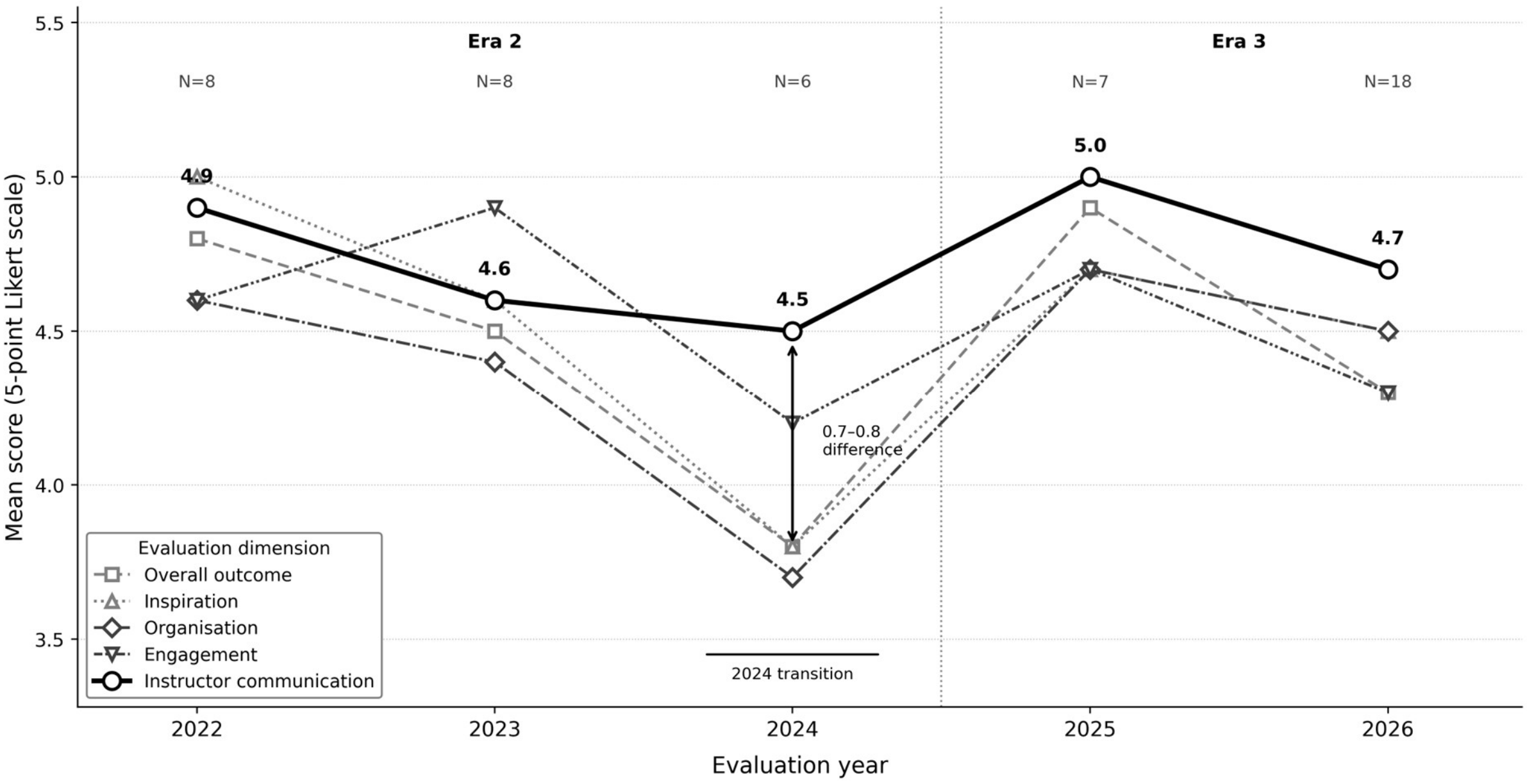

Figure 4.2. Course evaluation scores by year (2022–2026), N = 47.

The component-ranking item (Q7) adds nuance: graduates placed Lectures highest ($M = 4.35$, $SD=1.00$), then Projects ($M = 4.28$, $SD=0.88$) and Self-Study ($M = 4.22$, $SD=0.92$), with Formal Examinations as the lowest, which had the highest variance ($M = 3.56$, $SD=1.12$). Within the Teaching Quality scale ($M = 4.52$, $\alpha= 0.750$), Instructor Knowledge was rated highest ($M = 4.76$, $SD=0.54$) and Teaching Pace as the lowest, with the highest variance ($M = 4.15$, $SD=0.99$), consistent with the breadth of the non-traditional cohort.

**Qualitative corroboration:** Inductive coding of the 29 valid open-ended responses produced eight themes (Table 4.2). All theme percentages reported below use those 29 respondents as their denominator, and because a response could be assigned to more than one theme the percentages sum to more than 100%. Percentages taken from the course evaluations are reported separately and use the free-text comments of the five evaluation cohorts as their denominator. Theme T5 (Conceptual and Algorithmic Foundation, 55%), the most prevalent theme across all five cohort groups, captures what graduates recall years later: not specific syntax but the mechanism of how an algorithm reasons. Theme T3 (Confidence and Technology Openness, 38%) captures the accessibility shift, with 7 of 11 T3 responses from the 2025–26 cohort.

**Table 4.2. Qualitative theme frequency matrix (N = 29 valid responses); responses could be multiply coded, so percentages sum to more than 100%.**

| Theme | ≤2020 | 2021–2022 | 2023–2024 | 2025–2026 | Total | % Resp. |
|---|---|---|---|---|---|---|
| T5, Conceptual/Algorithmic Foundation | 5 | 5 | 2 | 4 | 16 | 55% |
| T3, Confidence and Technology Openness | 2 | 1 | 1 | 7 | 11 | 38% |
| T6, Real-World Application Insight | 4 | 2 | 1 | 3 | 10 | 34% |
| T1, Practical Skills and Coding Requests | 1 | 1 | 2 | 5 | 9 | 31% |
| T4, Career Direction and Opportunity | 2 | 1 | 2 | 2 | 7 | 24% |
| T2, Instructor Influence and Enthusiasm | 0 | 2 | 0 | 5 | 7 | 24% |
| T7, Academic and Research Impact | 1 | 0 | 1 | 0 | 2 | 7% |
| T8, Cross-Domain Communication | 0 | 2 | 0 | 0 | 2 | 7% |

Two graduate responses illustrate the two dominant themes.

| |
|---|
| *“Gaining insight into the low-level mathematical concepts, which I found very analogous to general problem-solving in life.”*<br>2025–26 graduate · Theme T5 (Conceptual Foundation) |
| *“I was somewhat shy about the topic and ML seemed unapproachable before the course. I ended up loving it and even taking an additional online course after.”*<br>2021–22 graduate · Theme T3 (Confidence Transformation) |

**Interpretation:** Together, T5 and T3 are consistent with the possibility that conceptual depth and psychological accessibility are compatible rather than competing, though the present design cannot establish this. The convergence of a stable instructor-communication score, a confidence-related survey item (Q18b, $M = 4.45$), and the two dominant themes is suggestive, but the evaluation record and the graduate survey, although separately collected, share the same self-report limitation, and all the evidence comes from a single institutional setting.

**What this finding cannot establish:** The qualitative themes derive from a single coder and a self-selected subset (29 of 40 graduate-survey respondents), so theme frequencies should be read as indicative, not representative. The evaluation data ($N = 47$ across five cohorts) provide a concurrent anchor collected separately from the survey. The evaluation dip and recovery is consistent with a structural-transition account but does not rule out cohort-specific factors in 2024.

## 4.3 Finding 3: The Instructor Dimension Is Associated with Perceived Career Impact, in Part Through Overlapping Measurement

**Table 4.3. Survey scale reliabilities and composite means (N = 40)**

| Scale | Items | $\alpha$ | Comp. M | Highest item (M) | Lowest item (M) |
|---|---|---|---|---|---|
| Teaching Design (Q3) | 4 | 0.726 | 4.47 | ML understanding: 4.60 | Theory–practice: 4.25 |

| Scale | Items | α | Comp. M | Highest item (M) | Lowest item (M) |
|---|---|---|---|---|---|
| Teaching Quality (Q4) | 4 | 0.750 | 4.52 | Instructor knowledge: 4.76 | Teaching pace: 4.15 |
| Instructor Role (Q8) | 3 | 0.788 | 4.62 | Enthusiasm: 4.85 | Influenced interest: 4.45 |
| Assessment Quality (Q9) | 3 | 0.802 | 4.29 | Grade accuracy: 4.41 | Exam fairness: 4.22 |
| Thesis Experience (Q12) | 4 | 0.784 | 4.50 | Research skills: 4.50 | Overall thesis: 4.50 |
| Career Impact (Q18) | 3 | 0.688 | 4.17 | Confidence in advanced technologies: 4.45 | Instructor motivation shaped goals: 3.90 |

**Table 4.4. Spearman's rank correlations, predictors of career impact (N = 40); large effect ≥ 0.50, medium ≥ 0.30, ns = not significant.**

| Predictor | Outcome | $r$ | $p$ | Effect |
|---|---|---|---|---|
| Instructor Role (Q8) | Career Impact | 0.678 | $< .001$ | Large |
| Clarity of Explanations (Q4 item) | Career Impact | 0.601 | $< .001$ | Large |
| Teaching Quality Composite (Q4) | Career Impact | 0.516 | .001 | Large |
| Practical Work Relevance (Q6) | Career Helpfulness | 0.514 | .001 | Large |
| Assessment Quality Composite (Q9) | Career Impact | 0.383 | .019 | Medium |
| Instructor Knowledge Alone (Q4 item) | Career Impact | 0.165 | .321 | ns |
| Theory–Practice Balance (Q3 item) | Career Helpfulness | 0.097 | .550 | ns |

The two scales are not fully independent in their wording. One Instructor Role item asks about the respondent’s interest in pursuing ML-related work, which is a career outcome, and one Career Impact item asks about the influence of instructor motivation, which is an instructor attribute. Part of the observed association may therefore be built into the instrument. To establish how much, the association was recalculated on the reduced scales that exclude each of these items in turn and then both together, so that the relationship between the remaining, cleanly separated items can be seen. Table 4.5 reports all four models with the reliability of each reduced scale.

**Table 4.5. Sensitivity of the Instructor Role and Career Impact association to conceptually overlapping items (N = 40)**

| Model | Instructor Role items | Career Impact items | ρ | p | Change from baseline | Spearman–Brown (2-item scales) |
|---|---|---|---|---|---|---|
| 0 Baseline | Q8a, Q8b, Q8c (α = 0.788) | Q18a, Q18b, Q18c (α = 0.688) | 0.678 | $< 0.001$ | N/A | n/a (both scales 3-item) |
| 1 Q8c removed | Q8a, Q8b (α = 0.750) | Q18a, Q18b, Q18c (α = 0.688) | 0.519 | $< 0.001$ | −0.159 (−23%) | Instructor 0.757 |
| 2 Q18c removed | Q8a, Q8b, Q8c (α = 0.788) | Q18a, Q18b (α = 0.688) | 0.569 | $< 0.001$ | −0.108 (−16%) | Career 0.715 |
| 3 Both removed | Q8a, Q8b (α = 0.750) | Q18a, Q18b (α = 0.688) | 0.406 | 0.009 | −0.272 (−40%) | Instructor 0.757; Career 0.715 |

Because the reduced scales contain only two items, Cronbach’s alpha is reported alongside the Spearman–Brown coefficient, which is the more appropriate index for two-item scales. Both reduced scales remain acceptable on that measure (Instructor Role 0.757, Career Impact 0.715). Excluding either item lowers the association, and excluding both lowers it by about 40%, from 0.678 to 0.406. Two things follow. The first is that a substantial part of the full-scale figure reflects the wording of the instrument rather than a relationship between two separately measured constructs, so the full-scale value overstates the case. The second is that the association holds up. In the strictest model, where no item on either side refers to the other construct, the relationship remains positive, of moderate size and statistically significant ($\rho = 0.406$, $p = 0.009$). The instructor association therefore remains present after correction, though smaller than the full scales imply, and it is reported below on that basis. The item-level pattern adds a further qualification. Instructor enthusiasm, the highest-rated item in the whole instrument ($M = 4.85$), is not significantly associated with any of the three career items ($\rho = 0.207$ to $0.282$). The association is carried instead by the items concerning motivation to continue beyond the course and influence on professional interest. Enthusiasm alone was not associated with the measured career outcomes; the association rests on directing students toward continued engagement.

**Result:** The Spearman correlation between the Instructor Role composite and Career Impact was the largest in the retrospective survey ($r = 0.678$, $p < 0.001$, $N = 40$). That figure should not be read at face value. The two scales are not fully distinct: one Instructor Role item asks whether the instructor influenced the respondent’s interest in pursuing ML-related work, and one Career Impact item asks whether instructor motivation shaped the respondent’s professional goals. Each scale therefore contains an item belonging conceptually to the other, and part of the association is built into the instrument. The sensitivity analysis in Table 4.5 recomputes the association with those items removed. Dropping the Instructor Role item gives $\rho = 0.519$, dropping the Career Impact item gives $\rho = 0.569$, and dropping both gives $\rho = 0.406$ ($p = .009$). The association therefore loses about 40% of its magnitude but remains moderate and significant, and it is on that reduced basis that it is reported here. Common method bias and retrospective halo effects apply in addition, since both constructs were measured by the same instrument at the same moment. The Instructor Enthusiasm item ($M = 4.85$) is the highest-rated of the 26 Likert items, and 24% of graduates spontaneously attributed career influence to the instructor in open-ended responses. Tables 4.3 and 4.4 report scale reliabilities and the correlation matrix.

**Interpretation:** Two instructor attributes show no association with career impact when taken on their own. Subject knowledge does not ($r = 0.165$, ns), and neither does enthusiasm, despite being the highest-rated item in the instrument ($\rho = 0.207$ to $0.282$, ns). What carries the association is the pair of items concerning whether students were motivated to continue engaging with ML beyond the course. The relevant instructor contribution is therefore not expertise or enthusiasm as such, but whether the teaching directed students toward continued engagement. Once the overlapping items are set aside, the instructor dimension no longer stands apart from the other design-related predictors. The corrected instructor association ($\rho = 0.406$) sits below clarity of explanation ($r = 0.601$), teaching quality as a whole ($r = 0.516$), and the practical relevance of the coursework ($r = 0.514$), all of which concern how the course was built rather than who taught it. The more defensible reading is therefore not that the instructor is the primary variable, but that several features of the course design, of which the instructor’s framing is one, are associated with what graduates report; assessment quality ($r = 0.383$) may function as a background condition rather than a driver. The eight-year KW cohort analysis found no significant differences across composites (Instructor Role: $H = 1.32$, $p = 0.859$), consistent with stable perceived quality across eras.

**What this finding cannot establish:** This association should be interpreted as perceived long-term influence rather than causal evidence of instructor impact, and about 40% of its original magnitude proved to be a property of the instrument rather than of the relationship it was intended to measure. Retrospective positivity and halo effects, graduates with positive careers attributing them to a memorable instructor, are plausible alternative explanations (Section 5.5). Because the instructor is also the researcher, the authors report the result with particular caution.

> *“I always loved, since high school, the idea that machines can learn but never really investigated how. I had the course with the instructor, and since then it has become my profession.”*
> 2021–22 graduate · Theme T2 (career redirection)

## 4.4 Finding 4: Conceptual Confidence and Demand for Implementation Co-occur

**Result:** The most frequent improvement request is for more in-class practical coding. It appears in both qualitative sources: Theme T1 was coded in 9 of the 29 graduate-survey respondents who gave open-ended answers (31%), and requests of this kind account for 41% of the free-text improvement suggestions recorded across the five course-evaluation cohorts (2022 to 2026). The request is concentrated in recent cohorts: five of nine T1 responses come from the 2025–26 group, who experienced the most fully developed Era 3 approach.

**Interpretation:** Read alongside T5 and T3, this pattern suggests a developmental sequence: the visual-intuition approach may first reduce the access barrier (T3), then support architectural understanding (T5), then generate appetite for implementation (T1). This is best read as a curricular finding rather than as evidence of collective agency: it tells us what graduates would like added to the course, not that they have come to shape or govern AI infrastructure in their workplaces (Cavalcante Siebert et al., 2023). The implication is not a return to mathematical-first implementation but a modular implementation tier built on the visual-intuition foundation, potentially using generative AI as a cognitive partner (Wilson & Burleigh, 2026) while students retain architectural oversight.

**What this finding cannot establish:** The growth of T1 in recent cohorts is based on small numbers and could reflect changing external expectations about coding and AI rather than a pedagogical effect.

Table 4.6 records the strongest group comparisons from the graduate survey. Job-ML relatedness produced the clearest group effects: ML job usage was higher for graduates in directly ML-related roles ($M = 3.89$) than in unrelated roles ($M = 2.07$; KW $H = 15.4$, $p<0.001$), and Career Impact showed a gradient across relatedness groups ($H = 6.09$, $p = 0.048$). Even graduates not in ML careers reported notable confidence (Technology Confidence $M \geq 4.36$).

**Table 4.6. Selected group comparisons from the graduate survey ($N = 40$)**

| Comparison | Group A ($M$) | Group B ($M$) | Test | $p$ |
| --- | --- | --- | --- | --- |
| ML job usage by role relatedness | Related: 3.89 | Unrelated: 2.07 | KW $H = 15.4$ | $< .001$ |
| Career Impact across relatedness groups | Directly related: 4.37 | Not related: 3.79 | KW $H = 6.09$ | .048 |
| Career Impact by thesis topic (ML vs. non-ML) | ML: 4.17 | Non-ML: 3.83 | Mann–Whitney | ns ($> .05$) |
| ML job usage by thesis topic | ML: 3.25 | Non-ML: 2.50 | Mann–Whitney | ns ($> .05$) |

## 4.5 Synthesis: The status of the evidence

The four findings rest on evidence of different kinds, and they should not all be read with the same confidence. Some claims are supported by direct measurement of assessed outcomes, others by what graduates report about their own experience, others by the interpretation of open-ended responses, and one level of the agency framework by theoretical reasoning alone. Composite summaries across such heterogeneous material risk implying a precision and comparability the underlying data do not support, since dimensions such as mathematical rigour or career transfer are interpretive constructs rather than quantities measured consistently across all three eras. Table 4.7 therefore sets out what kind of evidence stands behind each claim, which is the distinction that matters for how firmly each can be held.

**Table 4.7. Status of the evidence behind each claim.**

| Claim | Type of evidence | Basis | How firmly held |
| --- | --- | --- | --- |
| No statistically detectable decline in assessed outcomes across the three eras | Directly measured | Institutional grade register, $N = 130$, eight terms; KW $H = 5.87$, $p = 0.554$ | Firm, within this course |
| Grade attainment was distributed broadly rather than concentrated | Directly measured | Grade distribution, skewness $-0.89$; 60.8% at grades 10 or 12 | Firm, within this course |
| The Era 1 to Era 2 difference was +1.39 grade points | Directly measured, contested attribution | Era means, $n = 42$ and $n = 39$ | Measured firmly; cause not established |
| Instructional quality was perceived as stable through the redesign | Self-reported | Course evaluations, $N = 47$ across five cohorts; instructor communication 4.74/5.0 | Moderate; single instrument |
| Graduates report confidence in working with ML | Self-reported | Q18b confidence item, $M = 4.45$, $N = 40$ | Moderate; retrospective self-report |
| Graduates recall mechanism rather than syntax | Qualitative interpretation | Theme T5, coded in 16 of 29 open responses | Indicative; single coder |
| Conceptual confidence and demand for implementation co-occur | Qualitative interpretation | Theme T1, 9 of 29 responses; 41% of evaluation improvement comments | Indicative; small counts |
| The instructor dimension contributes to perceived career impact | Self-reported, partly instrument-driven | $r = 0.678$ composite, falling to $\rho = 0.406$ ($p = 0.009$) once overlapping items are removed (Table 4.5) | Moderate once overlap is removed |
| Subjective digital architectural agency is developed | Self-reported plus qualitative | Confidence items and Theme T3 | Moderate |
| Intersubjective digital architectural agency is developed | Theoretical inference from indirect evidence | Graduate accounts of explaining ML to colleagues | Tentative |

| Claim | Type of evidence | Basis | How firmly held |
|---|---|---|---|
| Collective digital architectural agency is developed | Theoretical inference only | No corresponding measurement in this study | Not evidenced; proposed for future work |

The claim that no decline was statistically detectable is supported by direct measurement and holds within this course, though non-significance is not the same as demonstrated equivalence. The claims about what graduates carry forward rest on self-report and on the coding of open-ended responses, and are correspondingly weaker. The collective level of the agency framework has no measurement behind it in this study and is put forward as a proposition for future work. Separating the claims in this way makes clear which parts of the argument a sceptical reader may reasonably resist, and which would require different data to take further.

# 5. Discussion

The four findings offer a set of complementary observations about ML education for non-traditional engineers, read here through the provisional lens of digital architectural agency. This discussion interprets each finding against engineering education theory, addresses the tensions they surface, and considers alternative explanations and boundary conditions before drawing implications.

## 5.1 Academic Quality Without Mathematical Gatekeeping

The shift toward visual-intuition instruction did not coincide with an observable decline in assessed academic outcomes. Among the completers of this spring-taught elective, the distribution of high grades and the absence of significant between-term differences (KW $p = 0.554$) sit uneasily with the assumption that high standards for non-CS students require mathematical gatekeeping as a sorting mechanism. The meaningful evidence is the grade distribution: a negatively skewed profile (skewness = −0.89) with 60.8% of students achieving grades 10 or 12, a mean of 8.71, and a +1.39-point era difference. The evidence is consistent with the view that decoupling conceptual understanding from notational fluency can allow a broader engineering population to reach high-level outcomes in this setting. The Era 2 grade difference (+1.39) is the clearest indicator: domain-specific cases appear to have let students use existing engineering expertise as scaffolding, shifting, in terms of Murray-Rust et al. (2024), from subjective anxiety toward intersubjective engagement. The Era 3 mean (8.73) is better read as continued broad attainment under the mature visual-intuition approach than as a return to Era 1 levels, though the modest sample still warrants caution.

The Era 1-to-Era 2 transition also offers a managed-reform model: the +1.39 mean difference and +19-point top-grade difference run counter to the performance dips often seen in pedagogical transitions (Eastwood & Louis, 1992). The absence of such a dip is consistent with situated cases reducing rather than adding cognitive load. The Era 2-to-Era 3 transition is different: the 2024 structural dip suggests that the more radical move to open-ended architectural problem-framing did produce one cycle of disruption, contained and resolved by 2025. A two-stage trajectory situating the content first, then introducing open-ended problem-framing may therefore be more manageable than a single jump from traditional instruction to full architectural autonomy.

## 5.2 Architectural Memory as a Durable Professional Competence

Theme T5 (55%, present across all cohort groups) is the most educationally significant pattern in the study. Graduates tend to recall the mechanism by which algorithms reason rather than the syntax, and this recall appears across cohorts rather than only in recent ones.

This kind of architectural memory is the competence that AI-enabled organisations increasingly require (Yılmaz & Gök, 2025). In the context of generative AI, the pattern is consequential: graduates who understand what a self-attention mechanism does, what a gradient represents, or how a decision boundary forms are better positioned to evaluate AI-generated code and reason about AI-enabled systems rather than deferring to them (Bearman & Ajjawi, 2023). Theme T3 (38%) complements T5 by indicating that this conceptual depth is accompanied by lasting psychological accessibility.

The persistence of mechanism recall over syntax recall is consistent with a broader principle in the transfer literature: abstracted, schematic understanding tends to survive longer and transfer more widely than procedural detail tied to a specific tool version or language (Yılmaz & Gök, 2025). For a population whose professional value lies in connecting ML to organisational problems rather than in writing production code, this is precisely the desirable asymmetry. A graduate who has forgotten the exact Python syntax for a gradient-descent loop but retains a clear mental model of what gradient descent does, iteratively adjusting parameters to reduce error, can still specify, supervise, and critique such a process in a professional setting, and can reacquire the syntax rapidly when needed, particularly with generative-AI assistance. The visual intuition approach appears, on this evidence, to invest the limited instructional time of a single course in the competence with the longer half-life. This interpretation should be treated with caution given the single-coder qualitative design, but the consistency of the dominant theme across every cohort group makes a pure recency or self-report artefact less likely.

## 5.3 The Instructor Dimension as a Secondary Explanation

The instructor dimension warrants discussion, but it should be kept in proportion. Taken at face value, the composite association ($r = 0.678$) is the largest in the survey, and 24% of qualitative respondents mention the instructor unprompted. Once both overlapping items are removed, however, the association falls by about 40% to $\rho = 0.406$ ($p = .009$, Table 4.5). It remains significant, so the instructor dimension is not an artefact, but at that level it sits below the design-related predictors rather than above them. There is a further reason for caution specific to this study: the first author coordinated the course, and a finding that foregrounds the instructor is exactly the finding most vulnerable to the dual role acknowledged in Section 3.5. The paper therefore treats the instructor dimension as a secondary explanation, contributing alongside the sequencing of content, the use of situated cases, and the relevance of the practical work, rather than as the principal mechanism (Gibson et al., 2023). The contrast between Instructor Knowledge alone ($r = 0.165$, ns) and the full composite ($r = 0.678$) suggests that expertise on its own is not what registers with graduates. Nor is enthusiasm, which shows no significant association with any career item despite being the most highly rated attribute in the survey. The association rests on whether students were motivated to carry on with ML after the course ended. The 2024 evaluation evidence, instructor communication holding at 4.5 while structural scores fell, is consistent with the instructor functioning as a stabilising factor during reform (Alphinas & Tambo, 2024). For institutions planning ML reform, the more defensible implication concerns the design of the teaching sequence rather than the individual teaching it: introducing mechanism before notation, using discipline-specific cases, and keeping the practical work close to recognisable professional problems. Support for instructors in framing ML as organisational design reasoning is worth pursuing alongside these, but on the present evidence it is a supporting measure rather than the primary lever.

## 5.4 The Productive Coding Tension: The Next Curricular Frontier

The growing demand for practical coding, coded in 31% of the 29 qualitative graduate-survey responses and accounting for 41% of the free-text improvement suggestions in the course evaluations, is the study’s most forward-looking pattern. Interpreted alongside T5 and T3, it is consistent with a developmental logic in which accessibility enables confidence, architectural memory enables evaluation, and confidence is accompanied by an appetite for implementation. The last of these is a curricular signal about what the course might add, not evidence that graduates have moved into governing AI systems. The implication is not a reversion to mathematical-first pedagogy but a modular implementation tier on top of the visual-intuition foundation, using generative AI as a cognitive partner (Wilson & Burleigh, 2026) to lower the syntax barrier while the conceptual foundation supports critical evaluation of AI-generated code. The two-tier model, foreground drivers ($r = 0.516–0.678$) and background conditions ($r = 0.351–0.383$), offers a heuristic for resource allocation: meet background conditions efficiently, then concentrate on instructor development and architectural framing.

## 5.5 Alternative Explanations and Boundary Conditions

Because the design is observational, single-institution, and partly retrospective, several alternative explanations deserve open consideration alongside the architectural-agency account.

**Assessment alignment.** The high grades may partly reflect close alignment between the project-based oral examination and the visual-intuition teaching, rather than deeper learning alone. Well-aligned assessment tends to raise measured attainment; the grade data cannot separate genuine competence gains from improved alignment.

**Selection and local grading practice.** Grade outcomes may be influenced by cohort selection (students electing an applied course suited to their strengths) and by local grading norms at a single institution. Without an external comparison cohort, these cannot be excluded.

**Halo effects and retrospective positivity.** The strong instructor–career association may partly reflect a halo effect or retrospective positivity, whereby graduates with satisfying careers attribute them to a memorable instructor. The retrospective survey design and the researcher’s dual role both amplify this concern.

**Limited Era 3 evidence.** Era 3 conclusions rest on 49 graded students across three examination terms (2024, 2025 and 2026) and three evaluation cohorts. The 2026 term contributes 27 of those students and therefore carries proportionally more weight in the Era 3 aggregate than any earlier term, so the pattern is reported as developing rather than settled and requires replication in subsequent terms.

**Population boundary.** The findings pertain specifically to non-CS postgraduate engineering cohorts at a business-oriented institution and may not transfer to research intensive or mathematically specialised programmes, where reduced mathematical rigour would be inappropriate.

Acknowledging these explanations does not negate the consistent patterns reported in Section 4; rather, it bounds their interpretation. Consistency across the three evidence streams makes a purely artefactual account less likely, though the streams share a single course and institution and cannot rule such an account out. The study is best read as providing evidence for associations that merit confirmatory, multi-institutional testing.

# 6. Implications, Contributions, and Conclusion

## 6.1 Transferable Design Principles for AI/ML Teaching

The implications for practice do not require wholesale curriculum redesign. They concern the sequencing of conceptual exposure, the framing practice of the instructor, and the progression from visual understanding toward scaffolded implementation. The three principles below are framed for transferability, as starting points other engineering educators can adapt, rather than as universally generalisable prescriptions.

**Principle 1: Architecture before notation.** Introduce each algorithm through colour-coded diagrams and plain-language metaphors before formal notation, so the formula arrives as a summary of an already-understood mechanism. In this study, this sequence was associated with long-term recall of algorithmic mechanisms and with the accessibility shift. Other educators can apply it independently of the specific instructor or course by maintaining consistent visual conventions across materials.

**Principle 2: Instructor modelling of professional reasoning.** Support instructors in framing ML as organisational design reasoning, modelling problem framing, uncertainty evaluation, and cross-disciplinary communication, rather than only delivering content. The corrected Instructor Role association with career impact, $\rho = 0.406$ once overlapping items are removed (Table 4.5), is moderate and significant but smaller than the composite suggested, and it is carried by items about motivating continued engagement rather than by enthusiasm as such. Instructor development is therefore offered as a supporting measure alongside Principles 1 and 3 rather than as the primary lever.

**Principle 3: Scaffolded implementation after conceptual grounding.** After visual-intuition foundations are established, add a modular implementation tier, using generative AI as a coding scaffold so students retain architectural oversight while the syntax barrier is lowered. Pairing this with discipline-specific cases (predictive maintenance, supply-chain analytics, organisational decision support) activates existing domain expertise (Beldad & Miedema, 2026).

## 6.2 Contributions to Engineering Education Research

This study makes three focused contributions. First, an ‘empirical contribution’: multi-cohort evidence across eight years combining institutional grade records ($N = 130$, eight spring exam terms, 2019–2026), evaluation data ($N = 47$, five cohorts 2022–2026), and a retrospective graduate survey ($N = 40$), providing temporal reach not previously available in the non-CS ML education literature, extending beyond shorter two-year studies to examine the residue of learning and career trajectory. Second, it develops and empirically explores the digital architectural agency framework, aligning three nested agency levels with specific survey items and qualitative themes (Table 2.1); these alignments make the construct approachable empirically, though the present design can explore rather than confirm it. Third, it offers transferable design principles: architecture before notation, instructor modelling of professional reasoning, and scaffolded implementation after conceptual grounding, each traceable to specific evidence in the dataset. A secondary methodological contribution is the two-tier foreground/background reading of pedagogical predictors, offered as a heuristic for resource allocation. Furthermore, four evidence-based teaching recommendations for non-traditional ML cohorts are listed in the table below (Table 6.1).

**Table 6.1. Evidence-based teaching recommendations for non-traditional ML cohorts**

| # | Recommendation | Evidence base (this study) | Practical implementation |
| --- | --- | --- | --- |
| **1** | Support instructor development in architectural framing, alongside the design measures below | Instructor Role–Career Impact $r = 0.678$, falling to $\rho = 0.406$ ($p = 0.009$) once overlapping items are removed (Table 4.5); 24% unsolicited attribution; note that enthusiasm alone shows no career association | Support instructors to frame machine learning as organisational design reasoning; model problem framing, uncertainty evaluation, cross-domain communication |
| **2** | Adopt visual intuition as the primary accessibility strategy | T5 55% mechanism recall; T3 38% confidence; Era 2 grade difference +1.39 | Introduce each algorithm via colour-coded diagrams and metaphors before notation; present formulas as summaries; keep visual conventions consistent |
| **3** | Integrate low-barrier coding with generative AI scaffolding | T1 coded in 31% of 29 qualitative responses; 41% of evaluation free-text improvement suggestions across five cohorts (2022–2026); growth in 2025–26 | Add a modular implementation tier after conceptual grounding; use generative AI as a scaffold while students retain architectural oversight |
| **4** | Use situated engineering cases throughout | Era 2 grade difference +1.39 coincides with domain-specific cases; broader success distribution | Replace generic benchmarks with disciplinary problems (predictive maintenance, supply chain analytics, decision support) |

## 6.3 Limitations and Future Research

Four limitations bound the contribution. The single-institution, non-CS postgraduate focus requires validation across other disciplinary, cultural, and institutional contexts (Gibson et al., 2023). The retrospective graduate survey carries recall and self-selection bias, only partly mitigated by concurrent grade and evaluation data. The Era 3 grade sample ($n = 49$ across three spring terms) is now comparable in size to the earlier eras, but 2026 alone contributes 27 of those students, so between-era comparisons remain sensitive to that single term and Era 3 is treated as a developing pattern. The single-coder qualitative design limits inter-rater reliability, and the researcher’s dual role as instructor warrants the causal caution maintained throughout. Future work should pursue controlled and multi-institutional designs, prospective tracking of professional trajectories, multi-coder qualitative analysis, and replication with civil engineering, architecture, and management science cohorts.

## 6.4 Conclusion

The transition from code users to digital architects is best understood, on this evidence, as a promising direction for engineering education in an AI-enabled world rather than a settled result. Non-traditional engineers who will work alongside AI-enabled systems need to reason about those systems, communicate about them across boundaries, and evaluate their outputs critically. A pedagogy that positions mathematical notation as the entry point may produce graduates who execute models they cannot explain; over the eight years examined here, a shift toward building architectural intuition first, with notation introduced as summary rather than prerequisite, coincided with academic outcomes that showed no statistically detectable decline, and with graduates who report durable conceptual recall and professional confidence. Those are the findings the design supports. Whether the instructional approach produced them, and whether the same approach would travel to other institutions, remain open questions.

A Spearman’s $r$ of 0.678 between Instructor Role and Career Impact initially appeared to identify the instructor as the dimension most strongly associated with perceived career outcomes. On closer examination, about 40% of that association is attributable to items that mention both constructs. The corrected value, $\rho = 0.406$, remains significant, so the instructor dimension is genuine, but it is better understood as one contributor among several features of the course design rather than as the principal one. The growing demand for practical coding among the most conceptually confident graduates points towards the next frontier: not a retreat to mathematical-first instruction, but a modular, AI-scaffolded implementation tier. Such a tier would also create a basis for investigating whether progression toward the collective level of digital architectural agency occurs at all, which the present study cannot establish. On this account, the digital architect is defined less by what they can code than by what they can evaluate, govern, and communicate, a definition around which programmes serving non-CS engineers might usefully be structured.

## References

Abichandani, P., Iaboni, C., Lobo, D., & Kelly, T. (2023). Artificial intelligence and computer vision education: Codifying student learning gains and attitudes. *Computers & Education: Artificial Intelligence, 5*, Article 100159. https://doi.org/10.1016/j.caeai.2023.100159

Alphinas, R., & Tambo, T. (2024). Generative AI learning environment for non-computer science engineering students: Coding versus generative AI prompting. In C. Goncalves & J. C. D. Rouco (Eds.), *Proceedings of the 4th International Conference on AI Research (ICAIR 2024)* (Vol. 4, pp. 20–29). Academic Conferences International. https://doi.org/10.34190/icair.4.1.3220

Anders, A. D., & Dux Speltz, E. (2025). Developing generative AI literacies through self-regulated learning: A human-centered approach. *Computers & Education: Artificial Intelligence, 9*, Article 100482. https://doi.org/10.1016/j.caeai.2025.100482

Arboleda, M., Vieira, C., & Chiu, J. L. (2023). Opening the machine learning black box for multidisciplinary students: Scaffolding from GUI to coding. In *2023 IEEE Frontiers in Education Conference (FIE)* (pp. 1–5). IEEE. https://doi.org/10.1109/FIE58773.2023.10343043

Barr, M., Nabi, S. W., & Andrei, O. (2025). The development of reflective practice on a work-based software engineering program: A longitudinal study. In *2025 IEEE 37th Conference on Software Engineering Education and Training (CSEE&T)* (pp. 53–61). IEEE. https://doi.org/10.1109/CSEET66350.2025.00012

Bearman, M., & Ajjawi, R. (2023). Learning to work with the black box: Pedagogy for a world with artificial intelligence. *British Journal of Educational Technology, 54*(5), 1160–1173. https://doi.org/10.1111/bjet.13337

Beldad, A. D., & Miedema, H. A. T. (2026). Introducing a framework for designing an interdisciplinary engineering curriculum: Educating new engineers for complex sociotechnical challenges. *European Journal of Engineering Education, 51*(1), 192–209. https://doi.org/10.1080/03043797.2025.2507243

Boutilier, J. J., & Chan, T. C. Y. (2023). Introducing and integrating machine learning in an operations research curriculum: An application-driven course. *INFORMS Transactions on Education, 23*(2), 64–83. https://doi.org/10.1287/ited.2021.0256

Braun, V., & Clarke, V. (2006). Using thematic analysis in psychology. *Qualitative Research in Psychology, 3*(2), 77–101. https://doi.org/10.1191/1478088706qp063oa

Brown, J. S., Collins, A., & Duguid, P. (1989). Situated cognition and the culture of learning. *Educational Researcher, 18*(1), 32–42. https://doi.org/10.3102/0013189X018001032

Camuffo, A., Gambardella, A., Kazemi, S., & Pandey, A. (2026). Beyond black boxes: Designing and testing agentic AI systems for strategy. *Strategy Science, 11*(1), 137–156. https://doi.org/10.1287/stsc.2025.0432

Cavalcante Siebert, L., Lupetti, M. L., Aizenberg, E., Beckers, N., Zgonnikov, A., Veluwenkamp, H., Abbink, D., Giaccardi, E., Houben, G.-J., Jonker, C. M., van den Hoven, J., Forster, D., & Lagendijk, R. L. (2023). Meaningful human control: Actionable properties for AI system development. *AI and Ethics, 3*(1), 241–255. https://doi.org/10.1007/s43681-022-00167-3

Cheung, L. H., & Dall’Asta, J. C. (2024). Human-computer interaction (HCI) approach to artificial intelligence in education (AIEd) in architectural design. *Eidos Journal, 17*(23), 109–131. https://doi.org/10.29019/eidos.v17i23.1282

Cotrini, C., Thorgeirsson, S., Solano, J., & Su, Z. (2026). Transforming confusion into diffusion: Advancing machine learning education via bottom-up instruction. In *Proceedings of the 57th ACM Technical Symposium on Computer Science Education V. 1* (pp. 232–238). Association for Computing Machinery. https://doi.org/10.1145/3770762.3772595

Eastwood, K. W., & Louis, K. S. (1992). Restructuring that lasts: Managing the performance dip. *Journal of School Leadership, 2*(2), 212–224. https://doi.org/10.1177/105268469200200206

Feng, T. H., Luxton-Reilly, A., Wünsche, B. C., & Denny, P. (2025). From automation to cognition: Redefining the roles of educators and generative AI in computing education. In *Proceedings of the 27th Australasian Computing Education Conference* (pp. 164–171). Association for Computing Machinery. https://doi.org/10.1145/3716640.3716658

Fudge, G., Rimu, A., Zorn, W., Ringle, J., & Barnett, C. (2025). Teaching machine learning to undergraduate electrical engineering students. *Computers, 14*(11), Article 465. https://doi.org/10.3390/computers14110465

Gibson, D., Kovanovic, V., Ifenthaler, D., Dexter, S., & Feng, S. (2023). Learning theories for artificial intelligence promoting learning processes. *British Journal of Educational Technology, 54*(5), 1125–1146. https://doi.org/10.1111/bjet.13341

Hackl, V., Müller, A. E., & Sailer, M. (2026). The AI literacy heptagon: A structured approach to AI literacy in higher education. *Computers & Education: Artificial Intelligence, 10*, Article 100540. https://doi.org/10.1016/j.caeai.2026.100540

Laupichler, M. C., Aster, A., Schirch, J., & Raupach, T. (2022). Artificial intelligence literacy in higher and adult education: A scoping literature review. *Computers & Education: Artificial Intelligence, 3*, Article 100101. https://doi.org/10.1016/j.caeai.2022.100101

Low, A., & Kalender, Z. Y. (2024). *Predictors and socio-demographic disparities in STEM degree outcomes: A UK longitudinal study using hierarchical logistic regression* [Preprint]. arXiv. https://doi.org/10.48550/arXiv.2408.05853

Marques, L. S., Gresse Von Wangenheim, C., & Hauck, J. C. R. (2020). Teaching machine learning in school: A systematic mapping of the state of the art. *Informatics in Education, 19*(2), 283–321. https://doi.org/10.15388/infedu.2020.14

Murray-Rust, D., Lupetti, M. L., Nicenboim, I., & van der Hoog, W. (2024). Grasping AI: Experiential exercises for designers. *AI & SOCIETY, 39*(6), 2891–2911. https://doi.org/10.1007/s00146-023-01794-y

Naseri, M. Y., Snyder, C., Biswas, G., Henrick, E. C., Hotchkiss, E. R., Jha, M. K., Jiang, S., Kern, E. C., Lohani, V. K., Marston, L. T., Vanags, C. P., & Xia, K. (2026). Student and instructor perceptions of data science integration into science and engineering courses. *European Journal of Engineering Education, 51*(3), 734–756. https://doi.org/10.1080/03043797.2025.2573223

Nieto-Leal, A., Vieira, C., Chacón, R., & Murzi, H. (2026). Exploring the use of prompts and AI-generated images to elicit explanations in engineering education. *Computer Applications in Engineering Education, 34*(2), Article e70173. https://doi.org/10.1002/cae.70173

Park, J. S., Moore, J. E., Sayal, R., Holmes, B. J., Scarrow, G., Graham, I. D., Jeffs, L., Timmings, C., Rashid, S., Johnson, A. M., & Straus, S. E. (2018). Evaluation of the “Foundations in Knowledge Translation” training initiative: Preparing end users to practice KT. *Implementation Science, 13*(1), Article 63. https://doi.org/10.1186/s13012-018-0755-4

Peñaranda, J. (2026). Algorithmic feedback vs. human feedback: A comparative study of generative AI in STEM assessment practices. *American Journal of STEM Education, 24*, 115–128. https://doi.org/10.32674/c2d27f86

Polasik, A., Suggs, A., & Kajfez, R. (2021). Work in progress: A study of variations in motivation and efficacy for computational modeling in first-year engineering students. In *2021 IEEE Frontiers in Education Conference (FIE)* (pp. 1–6). IEEE. https://doi.org/10.1109/FIE49875.2021.9637463

Santos-Jaén, J. M., León-Gómez, A., Valls Martínez, M. d. C., & Llorente Muñoz, V. (2025). University students’ perceptions of the impact of artificial intelligence in the business sector on their educational and professional development. *Education and Information Technologies, 30*(17), 24395–24428. https://doi.org/10.1007/s10639-025-13712-4

Schleiss, J., Bieber, M., Manukjan, A., Kellner, L., & Stober, S. (2022). An interdisciplinary competence profile for AI in engineering. In *Proceedings of the 50th Annual Conference of the European Society for Engineering Education (SEFI)* (pp. 1601–1609). Universitat Politècnica de Catalunya. https://doi.org/10.5821/conference-9788412322262.1288

Sibia, N., Richardson, A., Gao, A., Petersen, A., & Zhang, L. (2025). Student perspectives on the challenges in machine learning. In *Proceedings of the 30th ACM Conference on Innovation and Technology in Computer Science Education V. 1* (pp. 9–15). Association for Computing Machinery. https://doi.org/10.1145/3724363.3729107

Sommeillier, R., Quinlan, K. M., & Robert, F. (2021). Domain of validity framework: A new instructional theory for addressing students’ preconceptions in science and engineering. *Studies in Science Education, 57*(2), 205–239. https://doi.org/10.1080/03057267.2020.1824472

Sulmont, E., Patitsas, E. A., & Cooperstock, J. R. (2019). What is hard about teaching machine learning to non-majors? Insights from classifying instructors’ learning goals. *ACM Transactions on Computing Education, 19*(4), Article 33. https://doi.org/10.1145/3336124

Sundberg, L., & Holmström, J. (2024). Teaching tip: Using no-code AI to teach machine learning in higher education. *Journal of Information Systems Education, 35*(1), 56–66. https://doi.org/10.62273/CYPL2902

Tawfik, A. A., & Kolodner, J. L. (2016). Systematizing scaffolding for problem-based learning: A view from case-based reasoning. *Interdisciplinary Journal of Problem-Based Learning, 10*(1). https://doi.org/10.7771/1541-5015.1608

Tawfik, M., Petersen, A., Porter, L., & Zhang, L. (2025). Prerequisites and performance in a machine learning course: A quantitative analysis. In *Proceedings of the 25th Koli Calling International Conference on Computing Education Research* (pp. 1–11). Association for Computing Machinery. https://doi.org/10.1145/3769994.3770020

Webb, M. E., Fluck, A., Magenheim, J., Malyn-Smith, J., Waters, J., Deschênes, M., & Zagami, J. (2021). Machine learning for human learners: Opportunities, issues, tensions and threats. *Educational Technology Research and Development, 69*(4), 2109–2130. https://doi.org/10.1007/s11423-020-09858-2

Weerts, H. J. P., & Pechenizkiy, M. (2022). Teaching responsible machine learning to engineers. In K. M. Kinnaird, P. Steinbach, & O. Guhr (Eds.), *Proceedings of the Second Teaching Machine Learning and Artificial Intelligence Workshop* (Vol. 170, pp. 40–45). PMLR. https://proceedings.mlr.press/v170/weerts22a.html

Wilson, A., & Burleigh, C. (2026). Generative artificial intelligence as a collaborative thought partner: Rethinking cognitive partnership, creativity, and knowledge work in the age of intelligent systems. *International Journal of AI in Pedagogy, Innovation, and Learning Futures, 1*(1). https://doi.org/10.46787/ijaipil.v2026i1.6963

Yan, C. (2025). Long-duration vocational education’s effects on individuals’ vocational identity, self-efficacy, and job satisfaction. *Behavioral Sciences, 15*(9), Article 1161. https://doi.org/10.3390/bs15091161

Ye, H., Liang, B., Ng, O.-L., & Chai, C. S. (2023). Integration of computational thinking in K-12 mathematics education: A systematic review on CT-based mathematics instruction and student learning. *International Journal of STEM Education, 10*(1), Article 3. https://doi.org/10.1186/s40594-023-00396-w

Yılmaz, T. Y., & Gök, M. (2025). Understanding pre-service teachers’ perceptions of the ideal learning environment for mathematical activities through drawings. *Behavioral Sciences, 15*(4), Article 517. https://doi.org/10.3390/bs15040517

Zhai, X., Pellegrino, J. W., Rojas, M., Park, J., Nyaaba, M., Cohn, C., & Biswas, G. (2026). *Science literacy: Generative AI as enabler of coherence in the teaching, learning, and assessment of scientific knowledge and reasoning* [Preprint]. arXiv. https://doi.org/10.48550/arXiv.2603.06659